\documentclass{article}
\usepackage{arxiv}
\usepackage[T1]{fontenc}

\usepackage{microtype}
\usepackage{cite}
\usepackage{amsmath,amssymb,amsfonts}
\usepackage{graphicx}
\usepackage{textcomp}
\usepackage{xcolor}
\usepackage{url}
\usepackage{hyperref}
\usepackage{booktabs}
\usepackage{multirow}
\def\BibTeX{{\rm B\kern-.05em{\sc i\kern-.025em b}\kern-.08em
    T\kern-.1667em\lower.7ex\hbox{E}\kern-.125emX}}

\newcommand{\krn}[0]{\texttt{**kern}}

\begin{document}

\title{Optical Music Recognition of Lead Sheets Using the New SheetSage-OMR Dataset}

\renewcommand{\shorttitle}{Optical Music Recognition of Lead Sheets}
\author{
    Zhongyi Huang\textsuperscript{1,2},
    Alexandre D'Hooge\textsuperscript{1,3},
    Yaolong Ju\textsuperscript{1}\thanks{Corresponding author.}
    \\[0.4em]
    \normalfont\textsuperscript{1}
    Great Bay University, Dongguan, China
    \\
    \textsuperscript{2}
    Guangxi Normal University, Guilin, China
    \\
    \textsuperscript{3}
    Tsinghua Shenzhen International Graduate School, Shenzhen, China
    \\[0.3em]
}
\date{}

\maketitle

\begin{abstract}
Optical Music Recognition (OMR) of lead sheets converts page images of scores that combine melody and chords into symbolic music data, making large music collections searchable, editable, playable, and usable by computational music systems. Progress on this task has been limited by the lack of lead sheet datasets. We introduce SheetSage-OMR, a large-scale dataset that pairs lead sheet images with compact symbolic transcriptions, nearly 90 times larger than JAZZMUS, the only existing lead sheet OMR dataset. We additionally construct a real-image test set of scanned and photographed lead sheet images to evaluate performance under real acquisition conditions. Beyond data scarcity, existing lead sheet OMR systems have made limited use of large-scale visual pretraining. To investigate the use of pre-trained visual encoders for lead sheet OMR, we replace the original visual encoder of an autoregressive encoder-decoder model with ConvNeXt V2-Tiny and MuSViT, both of which are fine-tuned jointly with the decoder. On SheetSage-OMR and JAZZMUS, the best-performing configuration reduces the Symbol Error Rate (SER) from 5.28 to 0.28 and from 11.90 to 7.27, respectively. Together, these results establish a new performance benchmark for lead sheet OMR. The code and dataset will be made publicly available.
\end{abstract}


\section{Introduction}

Optical Music Recognition (OMR) aims to convert music score images into structured symbolic representations, enabling automated musical analysis, large-scale score digitisation, and broader accessibility of musical heritage~\cite{bainbridge2001challenge, rebelo2012optical}. Early OMR systems approached this goal through sequential pipelines involving staff-line detection and removal, symbol segmentation, and isolated symbol classification~\cite{bainbridge2001challenge, rebelo2012optical, calvo2020understanding}. The field has since transitioned to end-to-end architectures that directly map score images to symbolic sequences~\cite{calvo2017end, calvo2018camera,calvo2018end,vanderWel2017optical}. Subsequent work extended this to handwritten scores~\cite{baro2020handwritten} and improved sequence modelling through attention mechanisms~\cite{baro2020handwritten}, and Transformer decoders~\cite{li2023tromr, rios2021complete}. In parallel, several datasets have been introduced to support end-to-end OMR. PrIMuS~\cite{calvo2018end} provides monophonic staff-level images, while Camera-PrIMuS~\cite{calvo2018camera} augments the same corpus with realistic synthetic image distortions. GrandStaff~\cite{rios2023end} further enables multi-staff polyphonic OMR and has supported recent full-page autoregressive approaches such as the Sheet Music Transformer~\cite{rios2024sheet}.

\begin{figure}[h]
  \centering
  \includegraphics[width=0.7\linewidth, height=0.37\textheight, keepaspectratio]{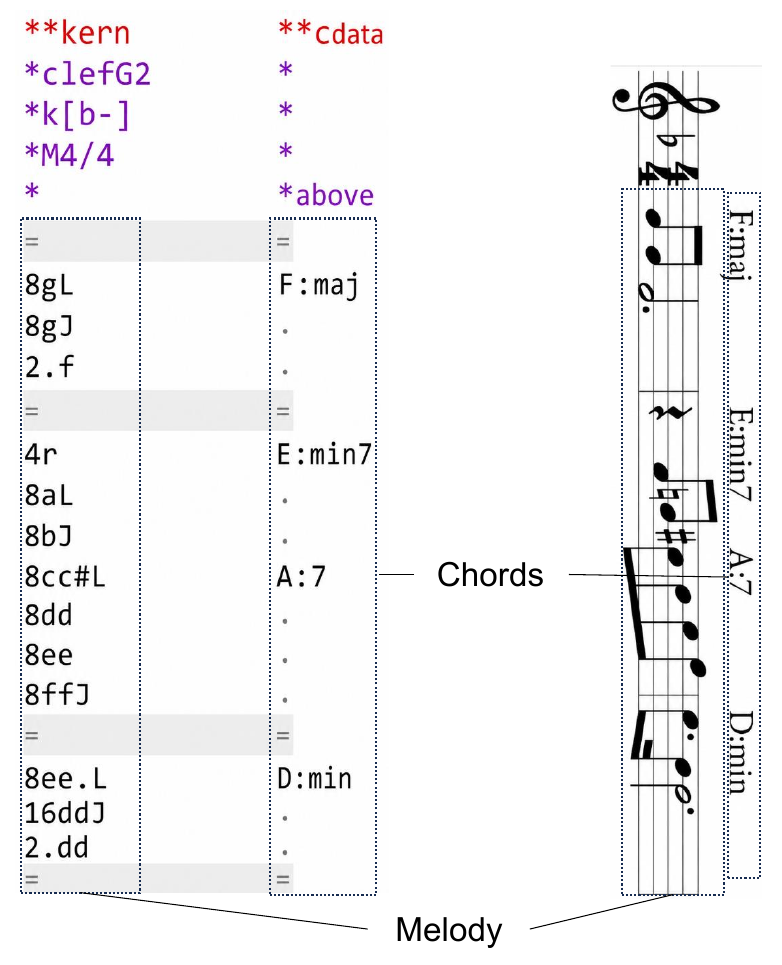}
  \caption{Example of a lead sheet (right) and its corresponding score symbols, using the \krn~\cite{humdrum_kern_reference} syntax (left), where melody and chords are highlighted.}
\label{leadsheet}
\end{figure}

Despite this progress, OMR for lead sheets remains largely unexplored. As shown in \autoref{leadsheet}, a lead sheet encodes the melody and chord symbols of a composition, providing a compact framework for improvisation widely used in popular and jazz music. An OMR system for lead sheets must transcribe both the melody notation and the chord symbols, which together represent complementary aspects of the same musical work. The melody specifies the pitches and durations of notes, while the chord symbols indicate the harmonic context. Even though melody notation and chord symbols can be recognised separately, this does not preserve the correspondence between them. A complete transcription of a lead sheet must preserve the alignment between melody notation and chord symbols along the musical timeline.

Overall, progress on lead sheet OMR has been limited by two factors. The first is the scarcity of data. The only publicly available dataset is JAZZMUS, which consists of 293 handwritten jazz lead sheet images covering 163 unique pieces~\cite{martinez2025optical}, a scale too limited to support reliable generalisation. Based on JAZZMUS, Martinez-Sevilla et al.~\cite{martinez2025optical} represent the first attempt to directly address the transcription of handwritten jazz lead sheets and demonstrate the feasibility of jointly transcribing melody and chord symbols.

The second limitation is the insufficient exploitation of pre-trained visual encoders for lead sheet OMR. In broader OMR tasks, recent studies have begun to investigate the use of pre-trained visual models. Setyo and Kusuma~\cite{setyo2024recognition} compare different pre-trained visual models for OMR and report strong performance with ConvNeXt-Tiny~\cite{liu2022convnet}. LEGATO~\cite{yang2025legato} adopts the pre-trained vision encoder from Llama 3.2-11B-Vision~\cite{meta2024llama32}, while MuSViT~\cite{penarrubia2026musvit} pre-trains a ViT encoder~\cite{dosovitskiy2020image} on 9.7 million score pages for full-page and staff-level OMR. Nevertheless, the use of pre-trained visual encoders for lead sheet OMR still remains underexplored.

We conduct the following work to address the existing limitations of lead sheet OMR:
\begin{itemize}
    \item We address the data scarcity limitation by proposing \textbf{SheetSage-OMR}, a large-scale dataset derived from SheetSage~\cite{donahue_melody_2022}, containing 26,144 lead sheet samples paired with their corresponding \krn~symbolic representations. We additionally construct a real-image test set containing 1,000 scanned and photographed lead sheet images for evaluation under real acquisition conditions. Table~\ref{tab:dataset_comparison} compares SheetSage-OMR with JAZZMUS~\cite{martinez2025optical} and other existing OMR datasets. Compared with JAZZMUS, the only existing lead sheet OMR dataset, SheetSage-OMR is nearly 90 times larger.

\begin{table}[h]
\centering
\caption{Comparison of SheetSage-OMR with existing OMR
datasets.
The Chords column indicates whether chord symbols are included.}
\label{tab:dataset_comparison}
\setlength{\tabcolsep}{0.7mm}
\begin{tabular}{lllll}
\toprule
Dataset & Samples & Type & Chords & Source \\
\midrule
PrIMuS~\cite{calvo2018end} & 87k & Monophonic & No & Rendered \\
GrandStaff~\cite{rios2023end} & 54k & Piano & No & Rendered \\
JAZZMUS~\cite{martinez2025optical} & 293 & Lead sheet& Yes & Handwritten \\
\midrule
\textbf{SheetSage-OMR} & 26k & Lead sheet & Yes & Rendered \\
& $2\times500$ & Lead sheet & Yes & Scan/Photo \\
\bottomrule
\end{tabular}
\end{table}

    \item We address the limited use of pre-trained visual encoders for lead sheet OMR by incorporating pre-trained visual encoders into an autoregressive OMR model following~\cite{rios2024sheet}, which has achieved state-of-the-art performance on lead sheet OMR~\cite{martinez2025optical}. We evaluate ConvNeXt V2-Tiny~\cite{woo2023convnextv2} and MuSViT~\cite{penarrubia2026musvit} for lead sheet transcription.

    \item Extensive experiments demonstrate strong performance on SheetSage-OMR and effective generalisation to real and handwritten score images. On SheetSage-OMR and JAZZMUS, the best-performing configuration reduces the Symbol Error Rate (SER) from 5.28 to 0.28 and from 11.90 to 7.27, respectively, achieving relative reductions of 94.7\% over the SMT baseline~\cite{rios2024sheet} and 38.9\% over the previous best result~\cite{martinez2025optical}. These results establish a new performance benchmark for lead sheet OMR.
\end{itemize}

The remainder of this paper is organised as follows. Section~\ref{sec:dataset} details the construction and properties of the new SheetSage-OMR dataset. Section~\ref{sec:methodology} introduces our OMR model, elaborating on the baseline architecture, pre-trained visual encoders, and data augmentation strategy. Section~\ref{sec:experiment} presents the experimental setup and implementation details. Section~\ref{sec:results} presents the quantitative and qualitative results. Finally, Section~\ref{sec:conclusion} concludes the paper and outlines potential directions for future research.

\section{Dataset}\label{sec:dataset}

\begin{figure}[htbp]
  \centering
  \includegraphics[width=\linewidth]{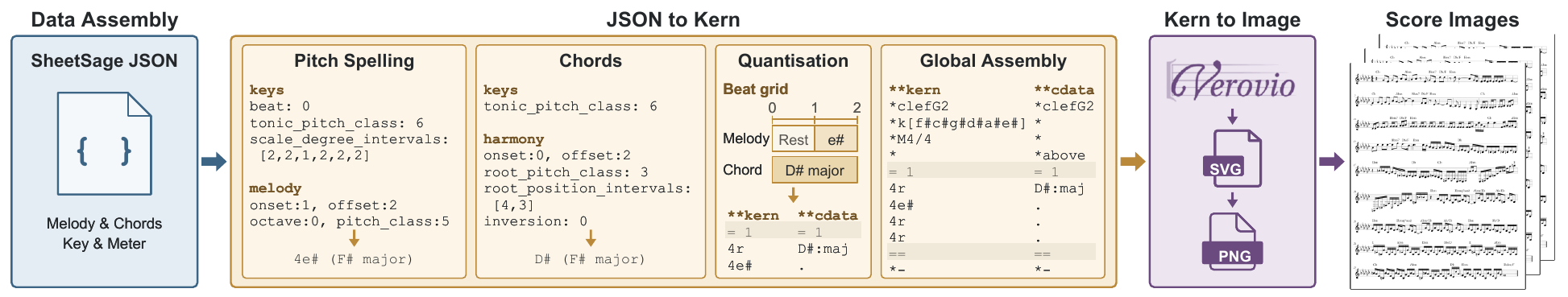}
  \caption{Overview of the SheetSage-OMR dataset creation pipeline. Starting from raw JSON annotations sourced from HookTheory (Section~\ref{sec:DA}), the pipeline converts melody and chord data into \krn~ symbolic format through four stages: pitch spelling (e.g. pitch class 5 in $F\sharp$ major key is resolved to 4$e\sharp$, a quarter-note $E\sharp$, rather than $F$), chord resolution (e.g. root pitch class 3 with interval vector $[4,3]$ in $F\sharp$ major key yields $D\sharp$ rather than $E\flat$), rhythmic quantisation and temporal alignment, and global assembly into a two-spine Humdrum document (Section~\ref{sec:J2K}). The resulting \krn~ files are then rendered into score images via Verovio and a headless Chromium browser (Section~\ref{sec:K2I}).}
\label{Dataset}
\end{figure}

This section describes the construction of the SheetSage-OMR dataset, as illustrated in Figure~\ref{Dataset}. We begin with data assembly (Section~\ref{sec:DA}), followed by the conversion of the source JSON annotations into \krn{} symbolic representations (Section~\ref{sec:J2K}). Next, we describe the rendering of the \krn{} files into score images and the construction of the real-image test set (Section~\ref{sec:K2I}), followed by dataset validation (Section~\ref{sec:DV}) and an overview of the resulting dataset (Section~\ref{sec:DO}).

\subsection{Data Assembly}\label{sec:DA}

Our source data comes from the crowd-sourced corpus introduced by Donahue et al.~\cite{donahue_melody_2022}, which was originally assembled to support melody transcription research. The publicly released JSON file\footnote{\url{https://github.com/chrisdonahue/sheetsage-data/raw/refs/heads/main/hooktheory/Hooktheory.json.gz}} contains beat-indexed melody annotations for 26,175 popular-music segments. While primarily designed for melody transcription, the corpus additionally contains time signatures, key signatures, and chord annotations. These elements enable the rendering of complete lead sheet
scores. 

Since grace notes cannot be reliably distinguished from short regular notes based on the source annotations, we exclude 30 music segments identified as containing grace notes and one empty segment, leaving 26,144 music segments.

Although the annotations already provide pitches and beat-indexed boundaries, converting this data into fully notated \krn~scores requires additional processing, as detailed below.

\subsection{JSON to Kern}\label{sec:J2K}

The second stage converts the source JSON annotations into a symbolic score representation. As shown in Figure~\ref{Dataset}, this conversion consists of pitch spelling, chord spelling, rhythmic quantisation, and global assembly. We choose \krn{} as the target symbolic representation due to its simple and compact form, compared to other formats such as MusicXML~\cite{martinez2025optical}. Its parallel-spine structure also represents melody and chord symbols separately while preserving their temporal alignment. The format has been adopted in recent OMR systems~\cite{rios2023end,rios2024sheet,martinez2025optical}.

\paragraph{Pitch Spelling}

In the source JSON annotations, melodies are encoded as beat-indexed onsets, durations, and integer pitch classes (0--11). This representation does not specify note spelling, which is required for standard music score generation. From the perspective of music theory, note spellings should be consistent with the underlying key signature. We therefore use the key information from the source JSON to derive note spellings from pitch classes accordingly. To account for key changes, each note follows the most recent key annotation. In-scale pitches are mapped to their corresponding scale-degree letter names, while chromatic pitches are resolved according to the active key context and circle-of-fifths proximity~\cite{drabkin2001circle}. The Pitch Spelling panel in Figure~\ref{Dataset} illustrates this process: under the key of F$\sharp$ major, pitch class 5 is spelled as E$\sharp$ rather than F$\natural$.

\paragraph{Chords}

Chord roots follow the same enharmonic spelling pipeline as melody notes, inheriting the active key context and applying circle-of-fifths proximity for chromatic roots. For inverted chords and complex chord structures, upper chord tones and bass notes are spelled to maintain internal harmonic consistency with the root. The resulting root, quality, and inversions are then combined into standard Harte shorthand labels~\cite{harte2005symbolic}. The Chords panel in Figure~\ref{Dataset} shows the same key-dependent spelling applied to chord-root pitch class
3, producing D$\sharp$ under the key of F$\sharp$ major.

\paragraph{Rhythmic Quantisation}

Because melody and harmony annotations contain independent floating-point timing values, we first merge both streams onto a shared temporal grid so that melody and chord events align beat by beat. This step determines which chord symbol accompanies each melodic event. The Rhythmic Quantisation panel in
Figure~\ref{Dataset} shows the melody and chord events
arranged on the resulting shared temporal grid. Floating-point onsets and durations are then quantised to discrete grid positions. Finally, any quantised duration that crosses a bar line or beat boundary is split into segments and connected by ties, yielding a unified metric representation.

\paragraph{Global Assembly}

The quantised tokens are assembled into a valid \krn{} file (see Figure~\ref{leadsheet}) structured into three parts: a metadata header, the event body, and a closing footer. The Global Assembly
panel in Figure~\ref{Dataset} shows the resulting melody
and chord tokens arranged in two parallel spines. The header declares two parallel spines: melodic sequences and chord symbols~\cite{humdrum_kern_reference}. Global attributes (clef, key signature, time signature) are written synchronously across both spines. The body is constructed by iterating through the unified timeline slice by slice, writing melody tokens and chord symbols as tab-separated rows. When a chord sustains across new melodic events, an explicit null token (\texttt{.}) is inserted in the harmony spine. Bar lines are inserted at measure boundaries. Key changes are inserted at the beats where they occur. Notes within
the same beat are grouped using beaming syntax. Finally, the footer appends bibliographical records and terminates both spines with the standard \texttt{*-} terminator, completing the generation of the target \krn~score file.

\subsection{Kern to Image}\label{sec:K2I}

As shown in the Kern to Image stage of Figure~\ref{Dataset}, each \krn{} file is first rendered into an SVG using Verovio.\footnote{\url{https://verovio.humdrum.org/}} We then convert the SVG to a PNG image.

The resulting SheetSage-OMR dataset contains 26,144 lead sheet samples, yielding 26,182 rendered score images after pagination.

To further evaluate lead sheet OMR under real-world conditions, we construct an additional test set using 500 lead-sheet samples that do not overlap with the SheetSage-OMR training, validation, or test splits. For each sample, we generate a score image using a music font randomly selected from five music fonts and print the score. We then acquire one scanned image and one smartphone photograph. Scanning is performed using two printers/scanners at resolutions of 200 and 300 dpi, while photographs are taken using two smartphones at different locations under different lighting conditions. This results in 500 scanned images and 500 smartphone photographs, for a total of 1,000 real score images. These settings introduce variations in font, scanning device, lighting condition, and image acquisition that are not present in the rendered images. All images retain the corresponding \krn{} transcription as ground truth.

\subsection{Dataset Validation}\label{sec:DV}

The \krn{} conversion pipeline was developed through careful iteration to ensure the musical correctness of the generated transcriptions. As a quality check, six experienced musicians each manually reviewed 30 to 50 distinct songs, examining both the generated \krn{} transcriptions and the corresponding rendered scores. No systematic transcription or engraving errors were identified.

The acquired real images were also manually checked to ensure that the score content was complete and legible and that each scanned image and photograph remained correctly paired with its corresponding \krn{} transcription.

\subsection{Dataset Overview}\label{sec:DO}

Table~\ref{tab:dataset_comparison} compares SheetSage-OMR
with existing OMR datasets. It is the first large-scale
lead sheet OMR dataset, roughly 90 times larger than the
only prior lead sheet dataset (JAZZMUS). The dataset
inherits the train/validation/test split defined by
Donahue et al.~\cite{donahue_melody_2022}, partitioned in
an 8:1:1 ratio split by artist name to prevent clips from
the same song or artist from appearing in multiple subsets
(21,206 / 2,180 / 2,758 samples). All rendered images share a fixed width but vary substantially in height depending on piece length. We further construct a real-image test set from 500 non-overlapping lead sheet samples, resulting in 1,000 scanned and photographed images, as described in Section~\ref{sec:K2I}.

\section{Methodology}\label{sec:methodology}

This section describes our proposed OMR method. We first detail the core model architecture (Section~\ref{sec:model_configuration}), including the baseline design and our enhancements leveraging pre-trained visual encoders. We then discuss the data augmentation techniques implemented (Section~\ref{sec:data_augmentation}).

\subsection{Model Architecture}\label{sec:model_configuration}

\begin{figure}[h]
  \centering
  \includegraphics[width=0.85\linewidth]{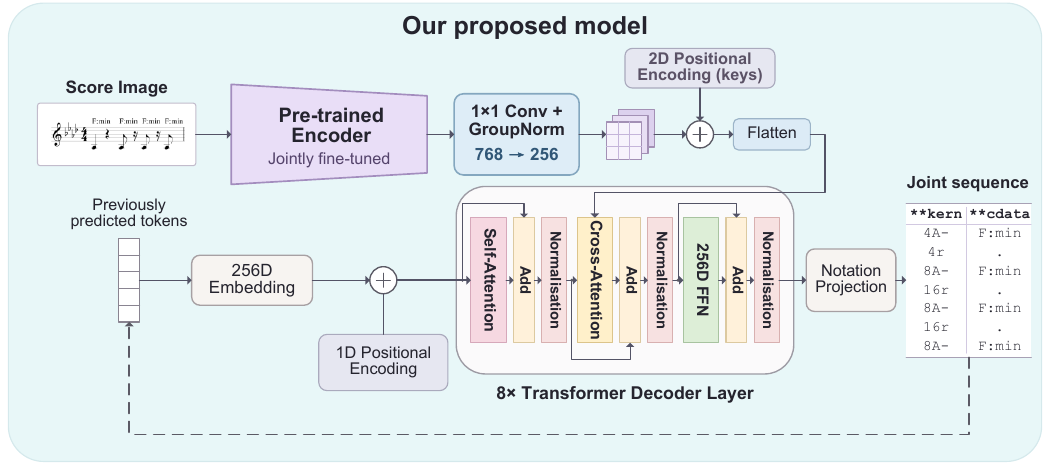}
  \caption{Architecture of our OMR model based on the Sheet Music Transformer~\cite{rios2024sheet}. The original CNN encoder is replaced with a pre-trained visual encoder, either ConvNeXt V2-Tiny~\cite{woo2023convnextv2} or MuSViT~\cite{penarrubia2026musvit}, which is jointly fine-tuned with the autoregressive Transformer decoder to generate a joint sequence of melody and chord symbols.}
  \label{Model Architecture}
\end{figure}

Our OMR model, illustrated in Figure~\ref{Model Architecture}, builds upon the Sheet Music Transformer (SMT)~\cite{rios2024sheet}, which consists of a CNN encoder and an autoregressive Transformer decoder. We adopt SMT as the baseline, as it has achieved state-of-the-art performance on lead sheet OMR~\cite{martinez2025optical}. To study the use of pre-trained visual representations for lead sheet OMR, we replace the original CNN encoder with either ConvNeXt V2-Tiny~\cite{woo2023convnextv2} or MuSViT~\cite{penarrubia2026musvit}.

We initialise both encoders with pre-trained weights and jointly fine-tune them with the rest of the model. ConvNeXt V2-Tiny directly outputs a 2D feature map, while the patch-token sequence produced by MuSViT is reshaped into a 2D feature map after removing the CLS token. For both encoders, the resulting features are projected from 768 to 256 channels using a $1\times1$ convolution and subsequently normalised using GroupNorm.

As both encoders output a 2D feature map, we retain the 2D positional encoding used by SMT~\cite{rios2024sheet}. After adding the positional encodings, the feature map is flattened to form the cross-attention memory passed to the autoregressive Transformer decoder. The decoder generates a single symbolic sequence containing the melody and chord symbols, represented by the \texttt{**kern} and \texttt{**cdata} spines, respectively.

\subsection{Data Augmentation}\label{sec:data_augmentation}

To improve robustness and generalisation, we apply offline data augmentation to the SheetSage-OMR training split, using augmentation strategies similar to those adopted in recent OMR work~\cite{rios2024sheet,dratschuk2026transcoda}. For each training page, we generate three additional variants by re-rendering the score with Verovio~\cite{pugin2014verovio} using paired music and text fonts and varying engraving parameters. We then apply mild affine transformations using OpenCV~\cite{bradski2000opencv}, followed by document-level degradations including paper-texture blending, brightness and contrast variations, Gaussian noise, horizontal streaks, and JPEG compression.

\section{Experiments}\label{sec:experiment}

We conduct experiments on our new SheetSage-OMR dataset and an additional real-image test set, and further evaluate our approach on JAZZMUS~\cite{martinez2025optical} (Section~\ref{sec:Experimental settings}). We provide implementation details for training and testing the baseline model and our proposed architecture (Section~\ref{sec:implementation_details}).

\subsection{Experimental Settings}\label{sec:Experimental settings}

\paragraph{SheetSage-OMR Dataset}
We use SheetSage-OMR as the primary dataset for evaluating lead sheet transcription. For our experiments on this dataset, we train the Sheet Music Transformer~\cite{rios2024sheet} as the baseline model. We then incorporate ConvNeXt V2-Tiny~\cite{woo2023convnextv2} and MuSViT~\cite{penarrubia2026musvit} as pre-trained visual encoders, and evaluate our data augmentation strategy to study their contributions to lead sheet transcription.

\paragraph{SheetSage-OMR-RealTest}
We evaluate the models on the real-image test set described in Section~\ref{sec:K2I}.

\paragraph{JAZZMUS Fine-tuning}
We further evaluate our models on JAZZMUS~\cite{martinez2025optical}, which contains handwritten jazz lead sheets and serves as a direct comparison with prior lead sheet OMR work. We follow the training-data setting of the best-performing configuration reported by Martinez-Sevilla et al.~\cite{martinez2025optical}, which uses both handwritten and synthetic score images. Pre-training has been shown to be crucial for effective training on JAZZMUS~\cite{martinez2025optical}, while fine-tuning addresses the domain shift from rendered to handwritten scores. Therefore, for each model configuration, we initialise from the best-performing SheetSage-OMR checkpoint and fine-tune the model on JAZZMUS.

\subsection{Implementation Details}\label{sec:implementation_details}

\paragraph{Tokenisation}
We adopt the medium-level tokenisation proposed by Martinez-Sevilla et al.~\cite{martinez2025optical}. For the melody spine, pitches are encoded as unique tokens, while accidentals, duration dots, ties, slurs, and beaming symbols are encoded separately. For the chord spine, the root, type, extensions, and bass are encoded separately when present. Other symbols, including time signatures, key signatures, clefs, spine definitions, and measure separators, are retained as complete tokens. 

\paragraph{Evaluation}
Following recent OMR work~\cite{rios2023end,martinez2025optical}, we use three edit-distance-based metrics, Character Error Rate (CER), Symbol Error Rate (SER), and Line Error Rate (LER). These metrics count the number of insertions, deletions, and substitutions required to transform the predicted \krn~output into the ground truth.

CER operates at the character level. SER operates on tab- and newline-separated symbols and is used as our primary evaluation metric. LER operates at the line level and counts an error if there is any difference between a predicted line and the corresponding ground-truth line. Since melody and chord symbols occurring at the same musical position are represented on the same line, LER also reflects errors in their alignment.

\paragraph{Training}
Our models are trained using the Adam optimiser and cross-entropy loss. Based on preliminary experiments, we use lower learning rates for the pre-trained visual encoders and their adapters than for the remaining model parameters. For SheetSage-OMR, we use an initial learning rate of $2\times10^{-5}$ for the ConvNeXt V2-Tiny encoder and adapter, $1\times10^{-5}$ for the MuSViT encoder and adapter, and $2\times10^{-4}$ for the remaining model parameters. The learning rates follow cosine decay according to the number of training samples processed. Training is performed with BF16 mixed precision and gradient clipping with a maximum norm of 1. We train for at most 200 epochs, evaluate on the validation set every five epochs, and apply early stopping after five consecutive evaluations without an improvement in validation SER exceeding 0.01 percentage points. We retain the checkpoint with the lowest validation SER.

For JAZZMUS fine-tuning, we reinitialise the optimiser and use initial learning rates of $2\times10^{-5}$ for the visual encoder and its adapter and $1\times10^{-4}$ for the remaining model parameters. The latter is halved relative to training on SheetSage-OMR to limit changes to the pre-trained weights during fine-tuning. Both the encoder and decoder remain trainable. We use the same cross-entropy objective and select the final checkpoint according to validation SER.

\section{Results}\label{sec:results}

\subsection{Transcription Performance}

The transcription performance across the three evaluation settings is reported in Table~\ref{tab:main_results}. Both ConvNeXt V2-Tiny and MuSViT consistently outperform SMT across the three evaluation settings, showing the effectiveness of pre-trained visual features for lead sheet OMR. With data augmentation, MuSViT achieves an SER of 0.28 on the rendered SheetSage-OMR test set and 0.30 on the real-image test set, compared with 5.28 and 55.78 for SMT, respectively. These improvements show that the use of pre-trained visual encoders is effective not only for rendered scores but also for score images acquired under real-world conditions.

Data augmentation brings a particularly large improvement on the real-image test set. This improvement may be attributed to the augmentation strategy, which explicitly simulates variations in illumination, paper appearance, noise, compression, and geometric distortion that occur during scanning and photography. On JAZZMUS, the best SER reaches 7.27, improving over the previous best result of 11.90~\cite{martinez2025optical}. This result further shows that the benefit of pre-trained visual encoders extends from typeset lead sheets to handwritten lead sheets.

\begin{table}[h]
\centering
\caption{Transcription results (\%) on the proposed SheetSage-OMR rendered test set, the proposed real-image test set, and the existing JAZZMUS dataset~\cite{martinez2025optical}. Results for~\cite{martinez2025optical} are cited directly from the original paper. Their model is based on the Sheet Music Transformer~\cite{rios2024sheet} and is initialised from a checkpoint pre-trained on polyphonic piano OMR~\cite{rios2024sheet}. The SMT results are obtained by training the Sheet Music Transformer~\cite{rios2024sheet} on SheetSage-OMR and fine-tuning it on JAZZMUS.}
\label{tab:main_results}
\small
\setlength{\tabcolsep}{1.2mm}
\begin{tabular}{@{}lccccccccc@{}}
\toprule
&
\multicolumn{3}{c}{\textit{SheetSage-OMR (Rendered)}} &
\multicolumn{3}{c}{\textit{SheetSage-OMR (Real)}} &
\multicolumn{3}{c}{\textit{JAZZMUS (Handwritten)}} \\
\cmidrule(lr){2-4}
\cmidrule(lr){5-7}
\cmidrule(lr){8-10}

Method
& CER $\downarrow$ & SER $\downarrow$ & LER $\downarrow$
& CER $\downarrow$ & SER $\downarrow$ & LER $\downarrow$
& CER $\downarrow$ & SER $\downarrow$ & LER $\downarrow$ \\
\midrule

Martinez-Sevilla et al.~\cite{martinez2025optical}
& -- & -- & --
& -- & -- & --
& 13.67 & 11.90 & 29.68 \\

SMT~\cite{rios2024sheet}
& 5.55 & 5.28 & 6.90
& 72.08 & 55.78 & 83.59
& 14.26 & 12.85 & 33.77 \\

Ours (ConvNeXt V2)
& 0.57 & 0.45 & 0.94
& 13.90 & 12.31 & 25.76
& 7.78 & 7.28 & 18.29 \\

Ours (MuSViT)
& 0.46 & 0.37 & 0.92
& 17.56 & 10.82 & 27.52
& 8.79 & 8.38 & 21.59 \\

Ours (ConvNeXt V2 + Aug.)
& 0.54 & 0.45 & 0.89
& 2.35 & 2.17 & 3.93
& 7.73 & 7.50 & \textbf{18.08} \\

Ours (MuSViT + Aug.)
& \textbf{0.34} & \textbf{0.28} & \textbf{0.67}
& \textbf{0.45} & \textbf{0.30} & \textbf{1.01}
& \textbf{7.68} & \textbf{7.27} & 19.54 \\

\bottomrule
\end{tabular}
\end{table}

\begin{figure}[h]
  \centering
  \includegraphics[width=0.7\linewidth]{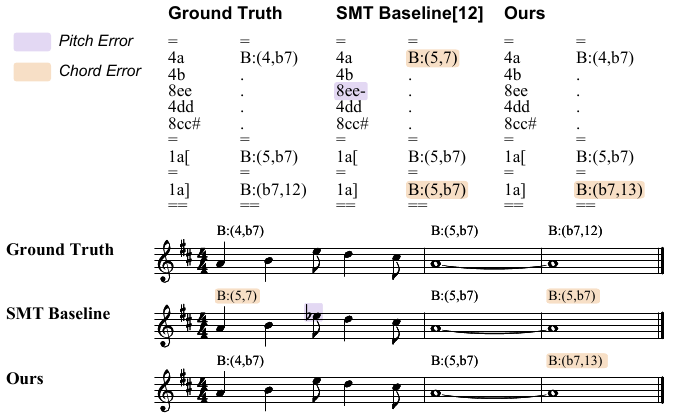}
  \caption{Measures 30 to 32 from Toby Fox's \textit{Snowy}.\protect\footnotemark[3] It demonstrates that our model corrects most of the chord and pitch errors produced by the SMT baseline~\cite{rios2024sheet} while retaining one chord error.}
\label{qualitative}
\end{figure}
\footnotetext[3]{\url{https://www.hooktheory.com/theorytab/view/toby-fox/snowy}, measures~30--32.}

\subsection{Qualitative analysis}\label{sec:QA}
To further illustrate the model's behaviour on the SheetSage-OMR dataset, we present a qualitative analysis of the transcription results generated by the SMT baseline~\cite{rios2024sheet} and our MuSViT model with data augmentation, along with the ground truth shown in Figure~\ref{qualitative}.

For chord transcription, the SMT baseline incorrectly transcribes the \texttt{B:(4,b7)} chord in the first measure as \texttt{B:(5,7)}, as indicated by the Chord Error in Figure~\ref{qualitative}. Our model correctly transcribes the chord symbol, while both models incorrectly transcribe the \texttt{B:(b7,12)} chord in the third measure. For melody transcription, the SMT baseline incorrectly adds a flat to the note E in the first measure, as indicated by the Pitch Error in Figure~\ref{qualitative}. Our model correctly transcribes the note.


\section{Conclusion and Future Work}\label{sec:conclusion}

In this paper, we first introduce SheetSage-OMR, a large-scale dataset for lead sheet OMR. It contains 26,144 lead sheet samples for popular music, comprising rendered score images paired with corresponding \krn~symbolic representations. We additionally construct a real-image test set by scanning and photographing the same 500 lead sheets, yielding 1,000 images for evaluation under real acquisition conditions. We also study the use of pre-trained visual encoders for lead sheet OMR by replacing the original visual encoder of the Sheet Music Transformer~\cite{rios2024sheet} with ConvNeXt V2-Tiny~\cite{woo2023convnextv2} and MuSViT~\cite{penarrubia2026musvit}, both of which are fine-tuned jointly with the autoregressive decoder. Experiments show that our best-performing configuration achieves 0.28\% SER on SheetSage-OMR and 0.30\% SER on the real-image test set, establishing a solid benchmark for real-world lead sheet OMR. On the handwritten JAZZMUS dataset, the best SER of 7.27\% improves over the previous best result of 11.90\%~\cite{martinez2025optical}.

Looking ahead, we will investigate pre-trained visual encoders on a broader range of lead sheet data and score styles. We will also explore more detailed evaluation metrics to better qualify transcription errors and their musical significance.

\bibliographystyle{references}
\bibliography{references}

\end{document}